\documentclass[prl,aps,superscriptaddress,reprint,floatfix]{revtex4-1}

\usepackage{amsmath,amssymb,bm}
\usepackage{booktabs}
\usepackage{array}
\usepackage{graphicx}
\usepackage[colorlinks=true,linkcolor=blue,citecolor=blue,urlcolor=blue]{hyperref}

\PassOptionsToPackage{hyphens}{url}
\makeatletter
\g@addto@macro\UrlBreaks{\do\/}
\makeatother

\begin{document}

\title{Complex momentum representation for nuclear reactions with complex optical potentials}
\author{Jian-You Guo}
\email[Corresponding author: ]{jianyou@ahu.edu.cn}
\affiliation{School of Physics, Anhui University, Hefei 230601, China}
\author{Quan Liu}
\email[Corresponding author:]{quanliu@ahu.edu.cn}
\affiliation{School of Physics, Anhui University, Hefei 230601, China}
\author{Xue-Jian Wang}
\affiliation{School of Physics, Anhui University, Hefei 230601, China}

\begin{abstract}
We present a kernel-free method for nuclear reactions combining the complex momentum representation with complex optical potentials. The momentum contour is discretized by Gauss-Legendre quadrature, with basis functions built from regular Coulomb functions at contour momenta and contour-dependent Sommerfeld parameters. Since all basis states share the point-Coulomb eigenvalue, the kinetic-plus-point-Coulomb Hamiltonian is strictly diagonal and only the short-range residual potential enters the matrix elements, removing the divergent Coulomb kernel. Scattering amplitudes follow from Born decomposition, solved by LU or spectral decomposition, the latter directly yielding resonance poles. For 30 MeV $\alpha+{}^{28}\mathrm{Si}$, both routes agree to $10^{-11}$ in amplitude and match Numerov results to the published four-digit precision. For $\alpha+{}^{113}\mathrm{In}$ at 16.1-32 MeV, the method reproduces measured angular distributions and satisfies the Coulomb-subtracted optical theorem at round-off level. One diagonalization gives all 25 partial-wave $S$-matrix poles, each verified by an independent Jost-function search to $10^{-13}$. Resonance poles and elastic observables thus emerge from a single calculation, and the contour construction extends naturally to coupled channels and breakup.
\end{abstract}

\maketitle

\section{Introduction}
The optical potential reduces the many-channel nuclear reaction problem to a one-body Schr\"odinger equation with a complex potential, whose imaginary part absorbs the flux into all non-elastic channels~\cite{Feshbach1958}. Elastic-scattering data are the standard source of optical-potential parameters and, for $\alpha$-induced reactions, an indispensable input to astrophysical reaction-rate calculations, where the $\alpha$-nucleus potential is extrapolated to the Gamow window of the $\gamma$ process~\cite{Kiss2013,Basak2024}. Determining that potential has itself become a precision enterprise: microscopic $\alpha$-nucleus potentials are being built from multiple-scattering theory~\cite{Vorabbi2025}, nuclear deformation and nonlocality are being resolved in the $(\alpha,n)$ channel of the $\gamma$ process~\cite{Le2026}, and new high-precision $\alpha$ elastic-scattering data have been measured on $^{88}$Sr and $^{144,148}$Sm~\cite{Korodi2026,Soto2026}, although global $\alpha$ potentials still spread by up to an order of magnitude at astrophysical energies. The traditional numerical machinery---Numerov integration with asymptotic Coulomb matching---is robust, but it treats one energy and one partial wave at a time and yields no spectral information: the resonance poles of the $S$ matrix, which encode the resonance energies and widths, must be extracted by separate, dedicated pole searches in the complex momentum or energy plane, searches that presuppose precisely the complex-plane continuation that a contour-based representation builds in from the outset.

Bound-state techniques invert this logic. In the complex scaling method, the radial coordinate is rotated into the complex plane so that resonance wave functions become square integrable, and the scattering problem is solved by diagonalization~\cite{Kruppa2007,Odsuren2014,Myo2020}; this route has recently been applied to optical-potential scattering~\cite{Liu2025,Liu2024}. The complex momentum representation (CMR) is its momentum-space counterpart: the momentum integration contour is bent into the lower half of the complex $k$ plane (a Berggren-type contour~\cite{Berggren1968}), which renders the continuum states on the contour square integrable and turns the scattering problem into a finite matrix problem. The discretized complex-momentum basis was introduced by Hagen \emph{et al.}~\cite{Hagen2004,Hagen2006} and systematically developed in the Gamow shell model (GSM)~\cite{Betan2002,Michel2002,Michel2021}. The CMR has since been applied to Dirac single-particle resonances~\cite{Li2016} and proton resonances, emission, and the proton drip line~\cite{Zhai2024,Wang2025}. These applications mainly address single-particle bound and resonant states; extending the bound-state approach to nuclear reactions with complex optical potentials remains an open problem.

For charged projectiles, the momentum-space formulation must contend with the $1/q^2$ singularity of the Coulomb interaction, which makes the bare Coulomb matrix elements diverge and demands a regularization prescription. We solve this problem by taking a singularity-free route: the basis functions are the regular solutions of the \emph{point-Coulomb} problem evaluated at the (complex) contour momenta, with contour-dependent Sommerfeld parameter $\eta_i=C/k_i$. Because every basis function satisfies the point-Coulomb equation with the \emph{same} eigenvalue, the kinetic-plus-point-Coulomb Hamiltonian is strictly diagonal in this basis, and only the short-range residual potential $\tilde V=V_{\mathrm{opt}}+V_{\mathrm{C}}^{\mathrm{sphere}}-V_{\mathrm{C}}^{\mathrm{point}}$ enters as a matrix element. No divergent kernel ever appears.

In this Letter we apply the CMR to nuclear reactions with complex optical potentials. After presenting the theoretical formalism, we validate the numerical machinery against the $\alpha$+$^{28}$Si scattering benchmark, and then apply it to $\alpha$+$^{113}$In elastic scattering with the local optical potentials of Basak et al.~\cite{Basak2024} over 16.1--32~MeV, fitted to the 16.1/19.5~MeV data of Kiss et al.~\cite{Kiss2013} and the 26--32~MeV data of Basak et al.

The Letter is organized as follows. We first present the theoretical formalism of the CMR with the Coulomb basis, then give the numerical details and results---the $\alpha$+$^{28}$Si benchmark, the $\alpha$+$^{113}$In $S$ matrix, resonance poles, and angular distributions, together with their comparison with experiment---and close with a summary. See Supplemental Material at [URL will be inserted by publisher] for the numerical verification of the orthonormality of the Coulomb basis on the contour.
\section{Formalism}
\label{sec:form}

The collision of two atomic nuclei is effectively described by an optical
model potential (OMP), here taken in the standard Woods--Saxon form, with
parameters tuned to reproduce measured elastic-scattering cross sections. For a
given angular momentum $\ell$, the radial Schr\"odinger equation incorporating
a local OMP is written as
\begin{equation}
\left[ T_{\ell}\left( r\right) +V_{\mathrm{N}}(r)+V_{\mathrm{C}}(r)-E\right]
u(r)=0,  \label{eq:sch}
\end{equation}
where $T_{\ell}\left( r\right) =-\frac{\hbar ^{2}}{2\mu }\frac{d^{2}}{dr^{2}}+
\frac{\hbar ^{2}}{2\mu }\frac{\ell(\ell+1)}{r^{2}}$, $\mu $ denotes the reduced
mass, and $E$ is the kinetic energy in the center-of-mass frame. Here
$V_{\mathrm{N}}(r)$ represents the nuclear interaction between the
projectile and the target; in the present study it is taken to be the
complex optical potential
\begin{equation}
V_{\mathrm{N}}(r)=-V_{v}f_{v}(r)-\mathrm{i}W_{v}f_{w}(r)-4\mathrm{i}%
W_{s}f_{s}(r)[1-f_{s}(r)],  \label{eq:opt}
\end{equation}
with $f_{x}(r)=1/[1+\exp ((r-R_{x})/a_{x})]$ and
$R_{x}=r_{x}\,(A_{\text{t}}^{1/3}+A_{\text{p}}^{1/3})$. These parameters
specify the depth, radius, and diffuseness of both the real and imaginary
volume and surface terms. The Coulomb potential $V_{\mathrm{C}}(r)$ is
constructed under the assumption of uniformly charged spheres:
\begin{equation}
V_{\mathrm{C}}(r)=%
\begin{cases}
\dfrac{Z_{1}Z_{2}e^{2}}{2R_{\mathrm{C}}}\left( 3-\dfrac{r^{2}}{R_{\text{C}%
}^{2}}\right) , & r\leq R_{\mathrm{C}}, \\[1.2em]
\dfrac{Z_{1}Z_{2}e^{2}}{r}, & r>R_{\mathrm{C}},%
\end{cases}%
\end{equation}
where $R_{\mathrm{C}}=r_{\mathrm{C}}\,(A_{\text{t}}^{1/3}+A_{\text{p}}%
^{1/3})$. In this work we solve Eq.~(\ref{eq:sch}) with bound-state
techniques rather than the conventional Numerov integration.

To simplify the calculations, we first separate the point Coulomb potential
from $V_{\mathrm{C}}(r)$:
\begin{equation}
V_{\mathrm{C}}^{\mathrm{point}}(r)=Z_{1}Z_{2}e^{2}/r .
\end{equation}
The remainder of $V_{\mathrm{C}}(r)$ is then combined with
$V_{\mathrm{N}}(r)$ to form the short-range residual interaction
\begin{equation}
\tilde{V}(r)=V_{\mathrm{N}}(r)+V_{\mathrm{C}}(r)-V_{\mathrm{C}}^{\mathrm{%
point}}(r),  \label{eq:tildeV}
\end{equation}
which vanishes identically beyond the charge radius $R_{\mathrm{C}}$. Adding
the point Coulomb potential to the kinetic term yields the unperturbed
Hamiltonian
\begin{equation}
H_{0}(r)=T_{\ell}\left( r\right) +V_{\mathrm{C}}^{\mathrm{point}}(r),
\end{equation}
so that the total Hamiltonian is given by
\begin{equation}
H=H_{0}\left( r\right) +\tilde{V}(r).
\end{equation}

To solve the Schr\"odinger equation, Eq.~(\ref{eq:sch}), we adopt the CMR
method: the wave vector $k$ is sampled along a contour in the complex
momentum plane, discretized with
Gauss--Legendre quadrature into nodes $k_{i}$ and weights $w_{i}$; the
complete contour set $\{k_{i},w_{i},i=1,2,\dots ,N\}$ is assembled by summing
over all intervals. The CMR basis is defined as
\begin{equation}
u_{i}(r)=\sqrt{\frac{2}{\pi }}\sqrt{w_{i}}\,F_{\ell}(\eta _{i},k_{i}r),\qquad
\eta _{i}=\frac{Z_{1}Z_{2}e^{2}\mu }{\hbar ^{2}k_{i}},
\end{equation}
where $F_{\ell}$ is the regular Coulomb function. The CMR basis is orthonormal
to high numerical accuracy,
\begin{equation}
\langle u_{i}|u_{j}\rangle =\frac{2}{\pi }\sqrt{w_{i}w_{j}}\int_{0}^{\infty
}F_{\ell }(\eta _{i},k_{i}r)F_{\ell }(\eta _{j},k_{j}r)\,\mathrm{d}r=\delta
_{ij},  \label{eq:orth}
\end{equation}

Since $u_{i}$ obeys the point-Coulomb equation
\begin{equation*}
\left[ T_{\ell}\left( r\right) +V_{\mathrm{C}}^{\mathrm{point}}\left( r\right)
\right] u_{i}\left( r\right) =\frac{\hbar ^{2}k_{i}^{2}}{2\mu }u_{i}\left(
r\right),
\end{equation*}
the Hamiltonian $H_{0}$ is strictly diagonal in the CMR basis. Together with
the short-range residual $\tilde{V}$, the matrix of $H=H_{0}+\tilde{V}$ reads
\begin{equation}
\begin{split}
H_{ij}& =\frac{\hbar ^{2}k_{i}^{2}}{2\mu }\,\delta _{ij}+\frac{2}{\pi }\sqrt{%
w_{i}w_{j}} \\
& \quad \times \int_{0}^{\infty }F_{\ell}(\eta _{i},k_{i}r)\,\tilde{V}%
(r)\,F_{\ell}(\eta _{j},k_{j}r)\,\mathrm{d}r.
\end{split}
\label{eq:Hmat}
\end{equation}
The eigenvalues of the matrix $H$ that lie inside the region enclosed by the
contour correspond to the poles of the resolvent exposed by that contour,
namely, the resonances and bound states, whereas the eigenvalues situated on
the contour itself represent nonphysical continuum
states~\cite{Berggren1968,Michel2009}.

The scattering amplitude is extracted through a Born decomposition,
\begin{equation}
f_{\ell}=f_{\ell}^{\mathrm{Born}}+f_{\ell}^{\mathrm{sc}},  \label{eq:born}
\end{equation}
where $f_{\ell}^{\mathrm{Born}}$ is the analytic Born amplitude of the
point-Coulomb problem, and the scattered part is obtained from
\begin{equation}
\begin{split}
& (E-H)\,|\psi ^{\mathrm{sc}}\rangle =\tilde{V}\,|F_{\ell}(\eta
_{0},k_{0}r)\rangle , \\
& f_{\ell}^{\mathrm{sc}}=-\frac{1}{E}\,\langle F_{\ell }(\eta _{0},k_{0}r)|%
\tilde{V}|\psi ^{\mathrm{sc}}\rangle ,
\end{split}
\label{eq:lseq}
\end{equation}
with the physical on-shell momentum $k_{0}=\sqrt{2\mu E}/\hbar $ and
$\eta_{0}=Z_{1}Z_{2}e^{2}\mu /\hbar ^{2}k_{0}$. In the CMR basis,
Eq.~(\ref{eq:lseq}) becomes the complex-symmetric linear system
\begin{equation}
\begin{split}
& (E-H_{ij})\,c_{j}=b_{i}, \\
& b_{i}=\sqrt{\frac{2}{\pi }}\sqrt{w_{i}}\int_{0}^{\infty }F_{\ell}(\eta
_{i},k_{i}r)\,\tilde{V}(r)\,F_{\ell}(\eta _{0},k_{0}r)\,\mathrm{d}r,
\end{split}
\label{eq:bvec}
\end{equation}
with
\begin{equation*}
f_{\ell}^{\mathrm{sc}}=-\frac{1}{E}\sum_{i}b_{i}c_{i}.
\end{equation*}

Equation~(\ref{eq:lseq}) is solved along two independent paths: \emph{path 1}
solves the linear system (\ref{eq:bvec}) via LU factorization; \emph{path 2}
employs the spectral decomposition of the complex-symmetric matrix $H$,
\begin{equation}
\begin{split}
f_{\ell}^{\mathrm{sc}}& =-\frac{1}{E}\sum_{n}\frac{d_{n}^{2}}{N_{n}\,(E-E_{n})},
\\
d_{n}& =\sum_{i}b_{i}c_{in},\qquad N_{n}=\sum_{i}c_{in}^{2},
\end{split}
\label{eq:spectral}
\end{equation}
where $E_{n}$ and $c_{in}$ are, respectively, the eigenvalues and the
components of the (biorthogonal) right eigenvectors of $H$, and the
normalization factors $N_{n}=\sum_{i}c_{in}^{2}$---equal to unity only for an
orthonormal eigenbasis---are retained explicitly. Across all runs reported below, the two paths agree to better than
$10^{-11}$ (Fig.~\ref{fig:sc}); \emph{path 2} is the one that
exposes the resonance poles through the eigenvalue spectrum $E_{n}$.

The optical theorem with Coulomb subtraction takes the form
\begin{equation}
\sigma _{\mathrm{el}}^{\mathrm{diff}}+\sigma _{\mathrm{reac}}=\frac{4\pi }{%
k_{0}}\,\mathrm{Im}f_{N}(0),  \label{eq:optth}
\end{equation}
where $\sigma _{\mathrm{el}}^{\mathrm{diff}}$ is the elastic cross section
with the pure Rutherford contribution removed and $f_{N}(0)$ is the nuclear
forward amplitude. This relation is verified by the two independent paths.

The resonance poles of $S_{\ell}$ are the zeros of the Jost function $J_{\ell}(k)$ with $\mathrm{Im}\,k<0$, i.e., the poles of the resolvent on the second sheet of the energy plane. In the CMR, these correspond exactly to the isolated eigenvalues $E_{n}$ of the matrix $H$ lying inside the contour region with $\mathrm{Im}\,E_{n}<0$ (bound states would instead have $E_{n}<0$ and $\mathrm{Im}\,E_{n}=0$). The resonance energy and width follow from
\begin{equation}
E_{n}=E_{r}-\mathrm{i}\,\frac{\Gamma }{2},  \label{eq:pole}
\end{equation}
with $k_{\mathrm{pole}}=\sqrt{2\mu E_{n}}/\hbar $ and $\mathrm{Im}\,k_{\mathrm{pole}}<0$. As an independent check, a Newton search for the zero of the Jost function converges to the same $k_{\mathrm{pole}}$ for every pole, with residual $\left\vert J_{\ell }\right\vert \leq 3\times 10^{-13}$.

\section{Numerical details and results}
\label{sec:results}
We now apply the formalism described above to two $\alpha$-nucleus
systems. As a first validation, we consider $\alpha$+$^{28}$Si elastic
scattering at an incident energy of 30~MeV for the $\alpha$ particle in the
laboratory frame. The $\alpha$-nucleus interaction parameters are taken from
Ref.~\cite{Liu2025}. A trapezoidal contour is used in the complex
momentum space: $(k_{r},k_{i})$ runs from $(0,0)$ to $(0.3,-0.3)$, then to
$(5.0,-0.3)$, back to $(5.0,0.0)$, and finally along the real axis to
$(25.0,0.0)$, all in fm$^{-1}$. The Gauss--Legendre node counts are 60 on the
left edge, $120+120$ on the bottom, 30 on the right edge, and 120 on the
real-axis tail, 450 in total. The radial mesh for the $\tilde{V}$ integrals
extends to $r_{\mathrm{max}}=20$~fm with step $x_{\mathrm{step}}=0.02$~fm
($N_{r}=1001$ points), far beyond the potential range ($\sim 12$~fm);
increasing $r_{\mathrm{max}}$ or refining the mesh leaves all results
unchanged at the $10^{-9}$ level.
\begin{figure}[tbp]
\centering
\includegraphics[width=8.5cm]{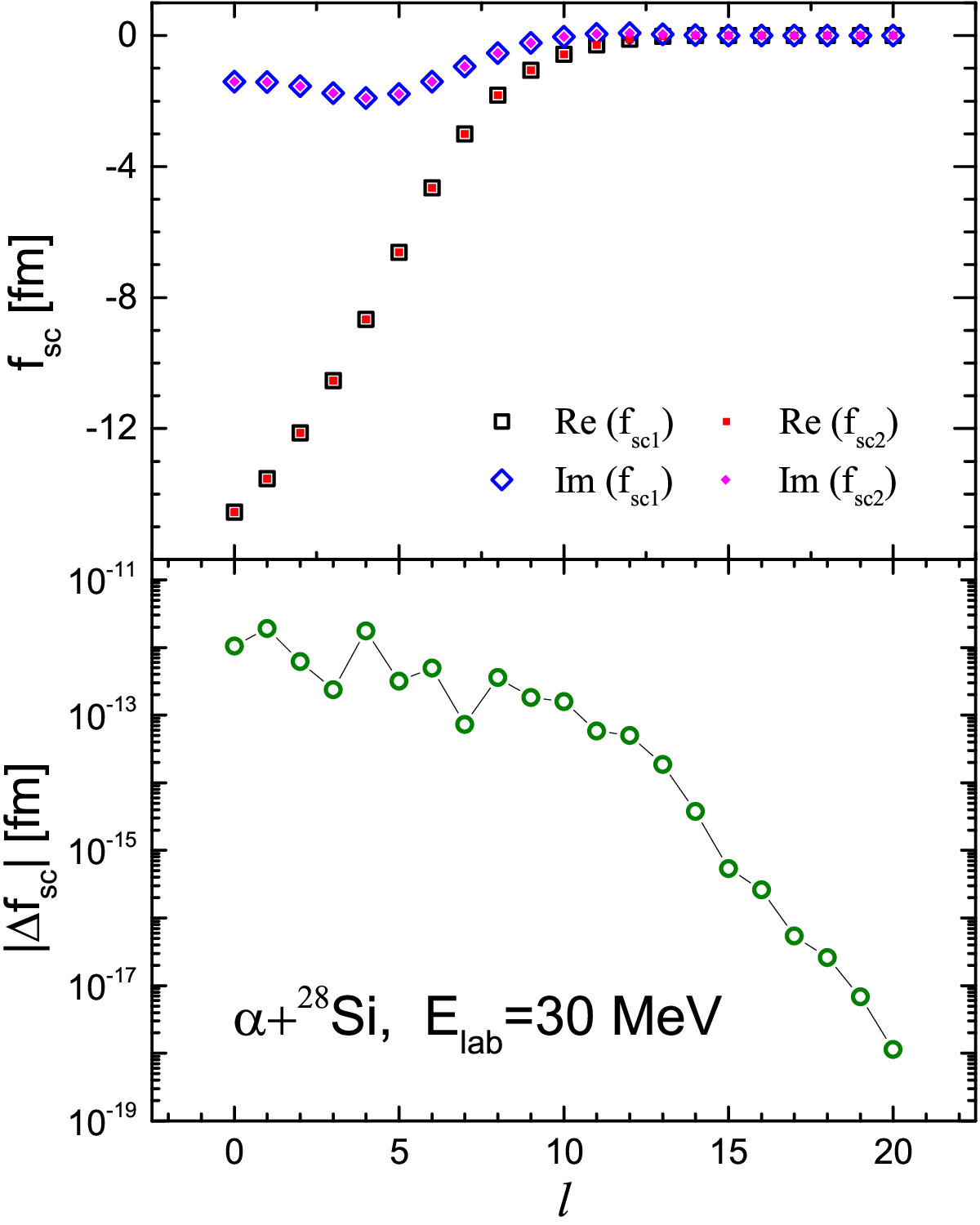}
\caption{Partial-wave scattering amplitudes for $\protect\alpha$+$^{28}$Si elastic
scattering at the laboratory energy $E_{\mathrm{lab}}=30$~MeV, obtained with
the present method along two independent paths. Top: real parts (squares)
and imaginary parts (diamonds) of $f_{\mathrm{sca}}$ (path~1, open symbols)
and $f_{\mathrm{sca2}}$ (path~2, filled symbols). Bottom: the modulus of the difference
$|\Delta f_{\mathrm{sca}}|$ between the two paths on a logarithmic scale.}
\label{fig:sc}
\end{figure}

From the top panel of Fig.~\ref{fig:sc}, the real and imaginary parts of the
scattering amplitudes from the two paths agree to better
than $10^{-11}$. As the angular momentum increases, the magnitude of the real
part decreases monotonically, while that of the imaginary part reaches a
maximum at $\ell=4$ and then also decreases monotonically. By
$\ell=15$, both parts are close to zero, so that truncating the partial-wave
sum at $\ell=20$ is sufficient for $\alpha$+$^{28}$Si elastic scattering.
From the bottom panel of Fig.~\ref{fig:sc}, the difference between the two
paths decreases exponentially with $\ell$; by $\ell=20$ it falls below
$10^{-18}$, and even the largest deviation is below $10^{-11}$.

\begin{figure}[tbp]
\centering
\includegraphics[width=8.5cm]{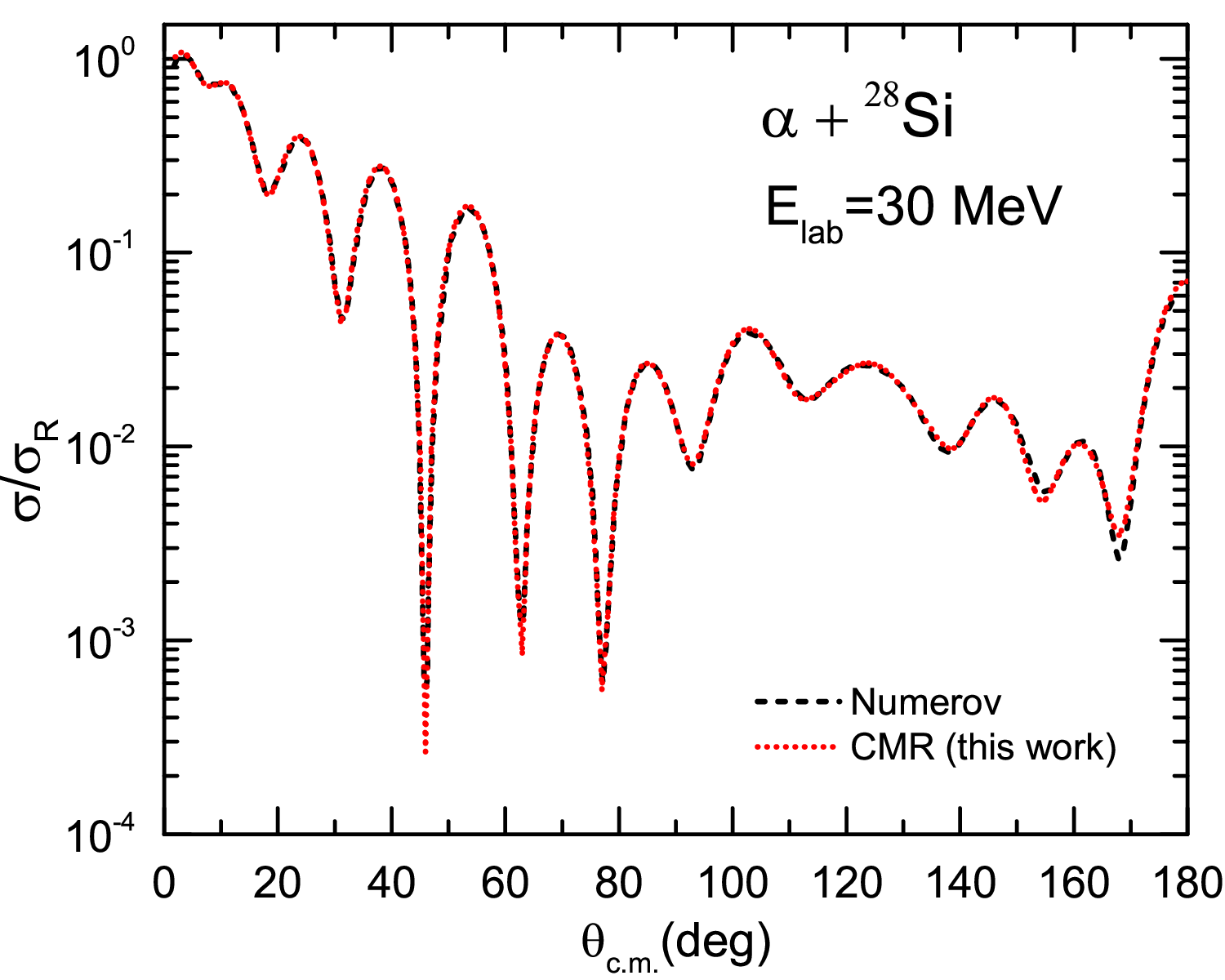}
\caption{Angular distribution of the ratio $\protect\sigma/\protect\sigma_{\mathrm{R}}$
for $\protect\alpha$+$^{28}$Si elastic scattering at
$E_{\mathrm{lab}}=30$~MeV, compared with an
independent Numerov calculation. The black dash-dotted curve is the
Numerov result and the red dotted curve is the result of this work.}
\label{fig:asi}
\end{figure}

As a further check, Fig.~\ref{fig:asi} compares the CMR angular
distribution for $\alpha$+$^{28}$Si with an independent Numerov
calculation.
From Fig.~\ref{fig:asi}, the present calculation matches the Numerov calculation
over the full angular range, confirming that the bound-state method
describes scattering as accurately as the conventional
scattering-state methods. It is
computationally simple, yields results for all partial waves at once, and
relies on no scattering boundary conditions, so that bound, resonant,
and scattering states are obtained within a single unified framework.

To compare the present results with the Numerov benchmark in detail,
Table~\ref{tab:smat} lists the $S$-matrix elements for selected angular
momenta, with all converged digits displayed.
The present calculation reproduces the Numerov benchmark for $\ell =11$--15 with
$\left\vert \Delta S\right\vert \leq 1.1\times 10^{-4}$, i.e., within the
rounding precision of the four published digits.
\begin{table}[t]
\caption{The present method versus the Numerov benchmark for $\protect\alpha$+$^{28}$Si at
30~MeV, benchmark values taken from Ref.~\protect\cite{Liu2025} (four published
digits).}
\label{tab:smat}
\begin{center}
{\small \setlength{\tabcolsep}{4pt}
\begin{tabular}{cccc}
\hline
\toprule $\ell$ & CMR & Numerov & $\left|\Delta S\right|$ \\
& $(S_r,S_i)$ & $(S_r,S_i)$ &  \\
\hline
\midrule 11 & (0.223004,0.081075) & (0.2230,0.0810) & $7.5\times10^{-5}$ \\
12 & (0.402083,0.220373) & (0.4020,0.2203) & $1.1\times10^{-4}$ \\
13 & (0.689716,0.259588) & (0.6897,0.2595) & $8.9\times10^{-5}$ \\
14 & (0.877339,0.171384) & (0.8773,0.1713) & $9.3\times10^{-5}$ \\
15 & (0.951254,0.090768) & (0.9512,0.0907) & $8.7\times10^{-5}$ \\
\bottomrule
\hline
\end{tabular}
}
\end{center}
\end{table}

\begin{figure}[tbp]
\centering
\includegraphics[width=8.5cm]{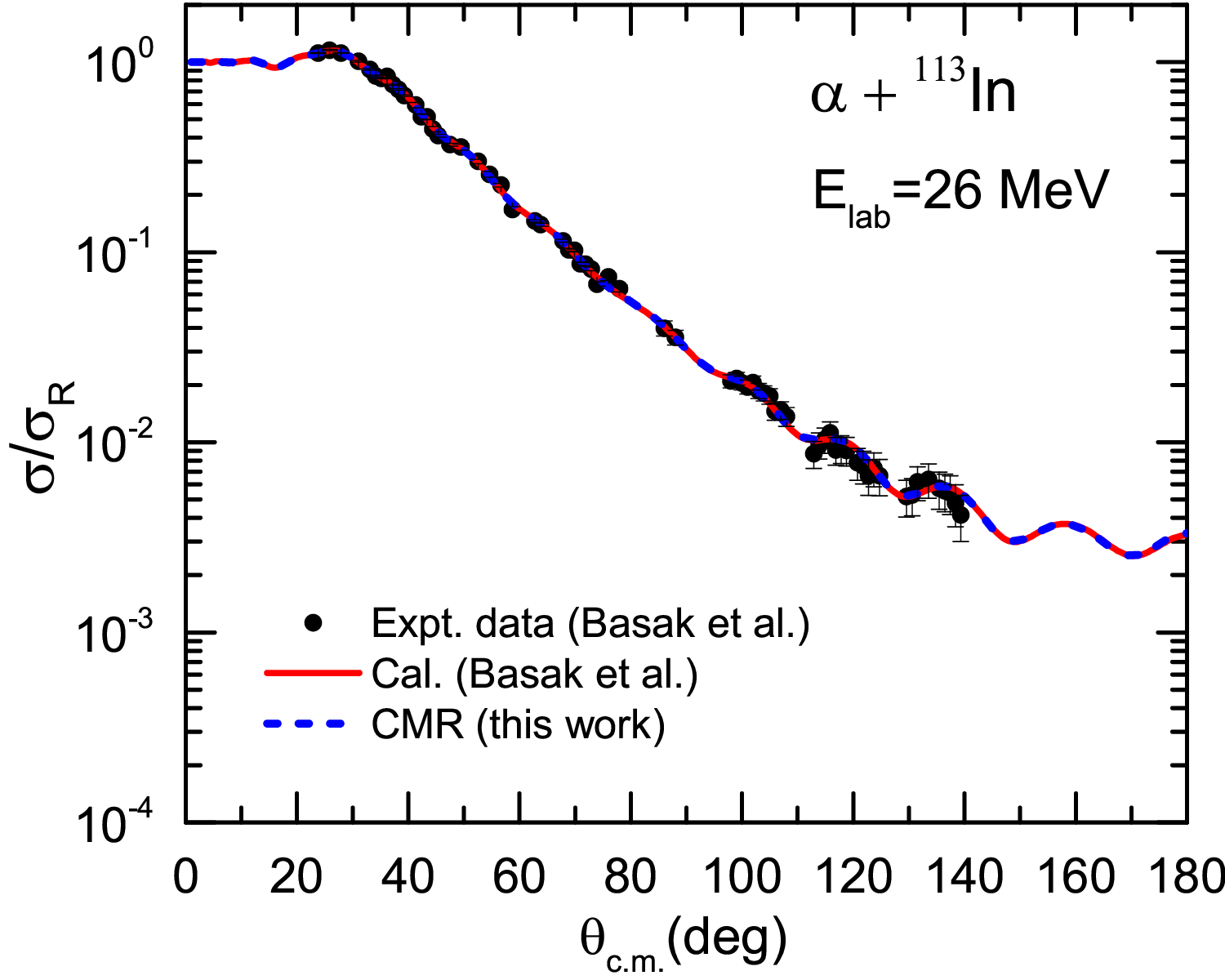}
\caption{Angular distributions $\protect\sigma/\protect\sigma_{\mathrm{R}}$ versus
the center-of-mass angle for $\protect\alpha$+$^{113}$In elastic scattering
at $E_{\mathrm{lab}}=26$~MeV. Blue dashed curve:
CMR results of this work; symbols: experimental data of Basak
\textit{et al.}~\protect\cite{Basak2024};
red solid curve: the local-potential calculation of
the original publication, taken from Fig.~4 of Basak
\textit{et al.}~\protect\cite{Basak2024}.}
\label{figaIn26}
\end{figure}

We next apply the method to $\alpha$+$^{113}$In elastic scattering with a complex optical potential. For this system we adopt the published potentials without any parameter adjustment: the local potentials of Basak et al.~\cite{Basak2024} at all five energies, whose 16.1 and 19.5~MeV entries were obtained by fitting to the experimental data of Kiss et al.~\cite{Kiss2013}.
The calculated angular distributions at $E_{\mathrm{lab}}=16.1$ and 19.5~MeV are compared with the theoretical results of Kiss et al.~\cite{Kiss2013} and the available experimental data; those at $E_{\mathrm{lab}}=26$, 29, and 32~MeV are compared with the calculations of Basak et al.~\cite{Basak2024} and the corresponding data. Across the full angular range, the CMR angular distributions $\sigma/\sigma_{\mathrm{R}}$ agree well with the experimental data and with the optical-model calculations of Kiss et al.~\cite{Kiss2013} at 16.1 and 19.5~MeV, and with those of Basak et al.~\cite{Basak2024} at 26, 29, and 32~MeV; one representative result is shown in Fig.~\ref{figaIn26}. Besides reproducing the experimental data, our calculations agree remarkably well with those of Basak et al.~\cite{Basak2024}.

The gross structure---the strong forward-angle Rutherford rise and
the oscillatory fall-off beyond $\theta\sim60^\circ$---is reproduced at all
five energies. The absorption, whose strength is quantified by
$\sigma_{\mathrm{reac}}$ (Table~\ref{tab:totals}), correctly suppresses the
back-angle elastic yield. The Coulomb-subtracted elastic
cross sections $\sigma_{\mathrm{el}}^{\mathrm{diff}}$ are negative at all
five energies: the nuclear absorption suppresses the elastic yield below the
Rutherford value, so that the interference term
$\int 2\mathrm{Re}(f_C^*f_N)\,d\Omega$ outweighs
$\int\left|f_N\right|^2d\Omega$ in $\sigma_{\mathrm{el}}^{\mathrm{diff}}$.
The optical-theorem identity
$\frac{4\pi}{k}\mathrm{Im}\, f_N(0)=\sigma_{\mathrm{el}}^{\mathrm{diff}}+
\sigma_{\mathrm{reac}}$ (last two columns of Table~\ref{tab:totals}) holds
to the round-off level of the quoted digits---an independent consistency
check of the CMR $S$-matrix elements, confirmed by both computational
paths.
\begin{table}[t]
\caption{Integrated cross sections (mb) from the CMR partial-wave sums
(path 1) for the five energies: $\protect\sigma_{\mathrm{el}}^{\mathrm{diff}}$
(Coulomb-subtracted elastic), $\protect\sigma_{\mathrm{reac}}$, their sum,
and the optical-theorem value
$\frac{4\protect\pi}{k}\mathrm{Im}\, f_N(0)$.}
\label{tab:totals}
\begin{center}
{\small
\begin{tabular}{ccccc}
\hline
\toprule $E_{\mathrm{lab}}$ & $\sigma_{\mathrm{el}}^{\mathrm{diff}}$ & $%
\sigma_{\mathrm{reac}}$ & $\Sigma$ & $\frac{4\pi}{k}\mathrm{Im}\, f_N$ \\
(MeV) & (mb) & (mb) & (mb) & (mb) \\
\hline
\midrule 16.1 & $-328.956$ & 335.291 & 6.335 & 6.335 \\
19.5 & $-664.930$ & 713.340 & 48.410 & 48.410 \\
26.0 & $-1044.970$ & 1242.943 & 197.973 & 197.973 \\
29.0 & $-1394.509$ & 1295.547 & $-98.962$ & $-98.962$ \\
32.0 & $-1719.908$ & 1373.350 & $-346.558$ & $-346.558$ \\
\bottomrule
\hline
\end{tabular}
}
\end{center}
\end{table}

\begin{figure}[t]
\centering
\includegraphics[width=8.5cm]{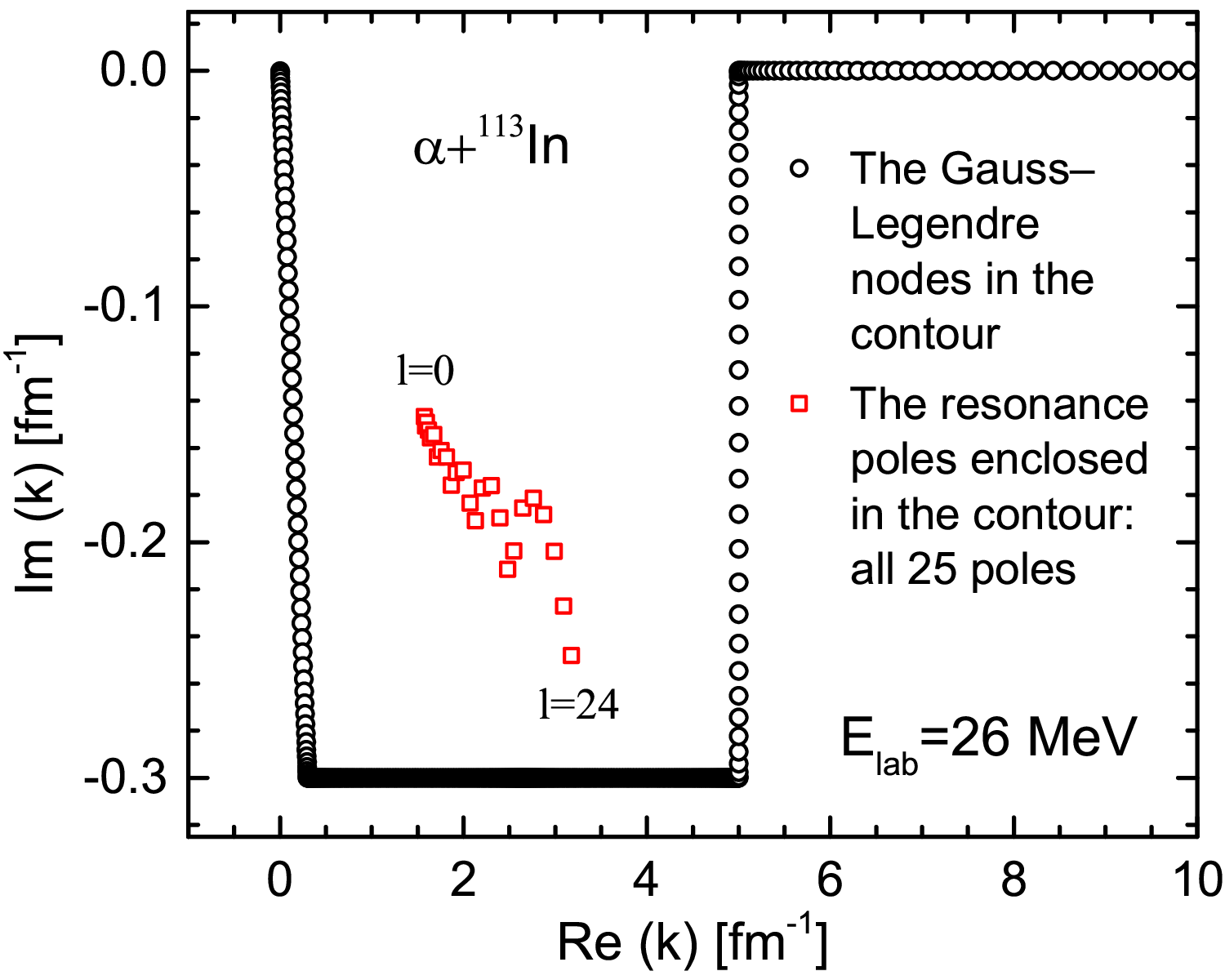}
\caption{The calculated resonance poles for $\protect\alpha$+$^{113}$In elastic scattering
at $E_{\mathrm{lab}}=26$ MeV. Open circles: the Gauss--Legendre nodes
distributed along the contour. Red open squares: the 25 resonance poles from $\ell=0$ to $\ell=24$.}
\label{fig:resonant}
\end{figure}

Diagonalizing the complex-symmetric matrix $H$ (path 2) for the 26~MeV
potential at each $\ell =0$--24 gives 450 eigenvalues per partial wave. The
eigenvalues with $\mathrm{Im}\,E_{n}<0$ lying inside the enclosed contour
region and away from the contour curve---the discretized continuum
eigenvalues sit within one Gauss--Legendre level spacing of the curve---are the exposed
$S$-matrix poles: one isolated eigenvalue is found per partial wave for all
$\ell =0$--24, and their positions in the complex momentum plane are
shown in Fig.~\ref{fig:resonant}. Each candidate is verified by an
independent Jost-function Newton search, which converges to a Jost-function
zero with residual $\left\vert J_{\ell}\right\vert \leq 2.9\times 10^{-13}$ for all 25 partial waves.

\section{Summary}
\label{sec:summary}
We have developed a novel approach to nuclear reaction studies that couples the complex momentum representation with reaction theory based on complex optical potentials---the foundation of elastic-scattering analyses and astrophysical reaction-rate evaluations. The method employs a Coulomb basis with contour-dependent Sommerfeld parameters $\eta_i=C/k_i$, rendering the point-Coulomb Hamiltonian exactly diagonal and thereby eliminating the divergent Coulomb kernel.

The method was first validated against the 30~MeV $\alpha$+$^{28}$Si Numerov benchmark~\cite{Liu2025}. Two independent CMR implementations produce amplitudes agreeing to better than $10^{-11}$, angular distributions matching the full Numerov results throughout the angular range, and $S$-matrices reproducing the benchmark to the published four-digit rounding precision.

The method was subsequently applied to $\alpha$+$^{113}$In elastic scattering using the local optical potentials of Basak et al.~\cite{Basak2024} over 16.1--32~MeV. The CMR results reproduce the measured angular distributions with high fidelity, agree with the established optical-model calculations of Kiss et al.\ and Basak et al., and satisfy the Coulomb-subtracted optical theorem at numerical round-off level. A single diagonalization per partial wave extracts all 25 $S$-matrix poles, each independently verified by a Jost-function search to $10^{-13}$. Resonance poles and elastic observables thus emerge from the same calculation, making the new method an accurate, kernel-free scheme for structure and reactions with complex potentials; its contour-based construction naturally extends to coupled channels and breakup.

\begin{acknowledgments}
This work was partly supported by the National Natural Science Foundation of
China under Grants No. 12475115, 12475116, and No. 11935001, and by the
Anhui project (Z010118169).
\end{acknowledgments}

\section*{Data availability}
The data are available from the corresponding author upon reasonable request.

\end{document}